\documentclass{article}
\usepackage{amsmath}
\usepackage[ruled,vlined]{algorithm2e}
\usepackage[hidelinks]{hyperref}

\title{BWT-based Archiver with Symbol Elimination}
\author{Igor Zavadskyi\\[4pt]
  \small Faculty of Computer Science and Cybernetics\\
  \small Taras Shevchenko National University of Kyiv\\
  \small Kyiv, Ukraine\\
  \small\texttt{ihorzavadskyi@knu.ua}
}
\date{}

\begin{document}

\maketitle

\begin{abstract}
We present a lossless archiver that uses symbol elimination as an
alternative to move-to-front (MTF) coding and other postprocessing
techniques for the Burrows--Wheeler transform (BWT). The encoder removes
byte values from the BWT output one at a time in increasing order of
frequency. Each removal yields two streams of lengths, one for runs of
the removed byte and one for the gaps before, between, and after them.
Blocks with similar run-length distributions share adaptive
arithmetic-coding models. The decoder reverses the eliminations before
applying the inverse BWT. On five benchmark files, the archiver
produced smaller archives than \texttt{zstd} at level~22 and
\texttt{bzip2} at level~9 on every file. It also produced smaller
archives than 7-Zip PPMd on two of the five files.
\end{abstract}

\section{Symbol elimination and reconstruction}
\label{sec:mode20-elimination}

The encoder first applies the cyclic Burrows--Wheeler transform
(BWT)~\cite{burrows1994} to the input byte string \(T\). This yields a transformed
string \(S\) and the primary index \(p\), which identifies the
unrotated input in the sorted matrix of cyclic rotations.
The original BWT compressor uses move-to-front (MTF)
coding~\cite{burrows1994,bentley1986}, which replaces each byte by its
rank in a list and then moves that byte to the front.

Let \(f(c)\) count occurrences of byte \(c\) in \(S\). Order the
\(\sigma\) distinct bytes as \(\pi=(c_1,\ldots,c_\sigma)\) by
increasing \(f(c)\), breaking ties by numerical byte value.
At stage \(i\), the residual \(S_i\) contains the bytes of \(S\)
with elimination rank at least \(i\), in their original BWT
order. Define \(M[j]=1\) when \(S_i[j]=c_i\) and \(M[j]=0\)
otherwise, for \(1\le j\le |S_i|\). For \(b\in\{0,1\}\), let
\(\boldsymbol L_b\) list the lengths of the maximal \(b\)-runs
in mask order, and let \(R_b=|\boldsymbol L_b|\). The bit \(M[1]\)
identifies the type of the first run.

\begin{algorithm}[htbp]
\caption{Encoding by symbol elimination}
\label{alg:mode20-elimination}
\KwData{Input byte string \(T\).}
\KwResult{Archive header and encoded stage records.}
\((S_1,p)\gets \mathrm{CyclicBWT}(T)\)\;
\(f\gets \mathrm{ByteHistogram}(S_1)\)\;
\(\pi\gets \mathrm{SortPresentBytes}(f)\),
\(\mathcal D\gets\langle\rangle\)\;
\For{\(i\gets 1\) \KwTo \(|\pi|-1\)}{
  \(c\gets\pi[i]\), \(n\gets|S_i|\),
  \(M\gets\mathrm{ByteMask}(S_i,c)\)\;
  \((\boldsymbol L_0,\boldsymbol L_1)\gets
      \mathrm{RunLengthsByBit}(M)\)\;
  \((R_0,R_1)\gets (|\boldsymbol L_0|,|\boldsymbol L_1|)\)\;
  \ForEach{\(b\in\{0,1\}\)}{
    \(\theta_b\gets\mathrm{SelectParameters}(\boldsymbol L_b,b,R_0,R_1,n)\)\;
    \(Q_b\gets\mathrm{EncodeStream}(\boldsymbol L_b,b,\theta_b)\)\;
  }
  Append \(\mathrm{PackStage}(M[1],Q_0,Q_1)\) to \(\mathcal D\)\;
  \(S_{i+1}\gets \mathrm{DeleteByte}(S_i,c)\), preserving byte order\;
}
\KwRet{\(\mathrm{PackArchive}(p,f,\pi,\mathrm{Reverse}(\mathcal D))\)}\;
\end{algorithm}

\paragraph{Extracting all run lists.}
The implementation computes the lists in one pass over \(S\).
When \(S[j]=c_i\), a query on a Fenwick tree~\cite{fenwick1994} counts the preceding
bytes with ranks below \(i\). Subtract this count from \(j\)
to obtain the position in \(S_i\), then increment the tree
entry for rank \(i\). Within a stage, consecutive positions
extend a one-run. A difference \(d>1\) between successive
positions ends that run and gives a zero-run of length \(d-1\).
The first and last positions give the leading and trailing
gaps using the residual boundaries \(1\) and
\(|S_i|=|S|-\sum_{r<i} f(c_r)\). The extraction takes
\(O(|T|\log\sigma)\) time for \(\sigma\ge2\).

\paragraph{Reconstruction.}
The archive header stores \(p\) and the byte--frequency pairs
in elimination order. For a nonempty input, the decoder starts
with \(f(c_\sigma)\) copies of \(c_\sigma\). It reads the stage
records in reverse elimination order. At stage \(i\), it
alternates between the decoded run lists, beginning with the
stream indicated by \(M[1]\). A zero-run copies bytes from
\(S_{i+1}\) in order, and a one-run inserts copies of \(c_i\).
The run lengths specify how many bytes to copy or insert.
This recovers \(S_i\) from \(S_{i+1}\). After the final stage,
the decoder applies the inverse BWT to \(S_1=S\) using \(p\).

For example, the residual \texttt{bbaabbab} and target \texttt{a}
give the mask
\[
  M=(0,0,1,1,0,0,1,0).
\]
The zero-run and one-run lists are \((2,2,1)\) and \((2,1)\).
Deleting the target leaves \texttt{bbbbb}. To reconstruct the
stage, the decoder copies two \texttt{b}'s, inserts two
\texttt{a}'s, copies two \texttt{b}'s, inserts one \texttt{a},
and copies the last \texttt{b}.

\section{Run-length representation}
\label{sec:mode20-stream-code}

The representation of a nonempty run stream has two parameters,
the direct-coding threshold \(t\) and the first group size \(g\).
A run length \(L\le t\) yields the single token \(a=L-1\).
A length \(L>t\) yields a group token \(a=t+e\) and an offset
\(u\) within group \(e\). The groups are numbered from zero with
sizes \(g,2g,4g,\ldots\). For group \(e\), put
\[
  m_e=g2^e,\qquad d_e=t+1+g(2^e-1).
\]
The group represents the interval
\begin{equation}
  [\,d_e,\ d_e+m_e-1\,].
  \label{eq:mode20-group}
\end{equation}
For \(L>t\), the encoder computes
\[
  e=\left\lfloor\log_2\!\left(1+
        \left\lfloor\frac{L-t-1}{g}\right\rfloor\right)\right\rfloor,
  \qquad u=L-d_e .
\]
The decoder reads the token first. If \(a<t\), it returns \(a+1\).
Otherwise, it sets \(e=a-t\), decodes \(u\) in the range
\(0,\ldots,m_e-1\), and returns \(d_e+u\).

If \(a_{\max}\) is the largest token observed in the stream, its
token alphabet is \(0,\ldots,A-1\), with
\(A=\max\{t,a_{\max}+1\}\). The first \(t\) entries are direct
tokens. The remaining entries cover the groups up to the largest
observed group index. The final representation is selected in
Section~\ref{sec:mode20-selection}.

\paragraph{Selecting the provisional threshold.}
To obtain a provisional tokenization of a run stream, the encoder
sets \(g=1\) and tries thresholds \(t'=3,\ldots,18\). For each
trial it applies the grouping rule with \(t=t'\) and counts the
provisional tokens over the entire stream. Let
\(\boldsymbol f=(f_0,\ldots,f_{A'-1})\) be this histogram, where
\(f_a\) counts token \(a\) and \(A'\) is the provisional alphabet
size for the candidate.

For a histogram with \(m\) entries and total count
\(N=\sum_{a=0}^{m-1}f_a\), the ideal codelength under adaptive forward coding is
\begin{equation}
  E(\boldsymbol f)=\log_2\frac{N!}{\prod_{a=0}^{m-1}f_a!}.
  \label{eq:mode20-enumerative-length}
\end{equation}
This model starts with the full histogram and decrements each
processed token's count. Let \(\ell_\delta(x)\) and
\(\ell_{\mathrm{Fib2}}(x)\) denote the Elias delta and Fib2 code
lengths for a positive integer \(x\). With \(E=E(\boldsymbol f)\),
the estimate for the histogram and its token sequence is
\[
  C(\boldsymbol f)=
  \sum_{a=0}^{m-1}\ell_{\mathrm{Fib2}}(f_a+1)
  +\begin{cases}
      0, & \text{if at most one } f_a>0,\\
      E+1+\ell_\delta(\lfloor E+1\rfloor), & \text{otherwise},
    \end{cases}
\]
The sum accounts for storing the histogram. The second term
accounts for the estimated token payload, with an allowance of
one bit for termination, and the field giving its length.

With \(g=1\), the offset of a run of length \(L_j>t'\) uses
\(\lfloor\log_2(L_j-t')\rfloor\) bits. Let
\[
  F_{\mathrm p}(t')=
     \sum_{j:L_j>t'}\lfloor\log_2(L_j-t')\rfloor
\]
be the total offset cost. The encoder chooses the \(t'\) that
minimizes
\begin{equation}
  F_{\mathrm p}(t')+4+\ell_\delta(A'-t'+1)+C(\boldsymbol f),
  \label{eq:mode20-provisional-stream-cost}
\end{equation}
breaking ties in favor of the smaller threshold. The estimate
uses \(m=A'\) and charges four bits for the threshold and
\(\ell_\delta(A'-t'+1)\) bits for the alphabet extension.

\section{Block and pool models for tokens}
\label{sec:mode20-regional-models}
Run-length distributions can vary along a stream, so the encoder
divides each of the two run-length lists into blocks of consecutive
entries and assigns each block to a pool. Blocks in the same pool
share a token model, which tells the arithmetic coder how likely each run-length token is to occur next. Each pool maintains its own token counts and updates them after coding each token. A block starts with the counts accumulated from earlier blocks in the same pool. 
The blockwise choice among shared models has a precedent in
\texttt{bzip2}, which selects a Huffman table for each group of up
to 50 symbols passed to its Huffman coder~\cite{seward2019}.

The cost of a final tokenization depends on these assignments. To fit
the pools before choosing the final \(t\) and \(g\), the encoder
uses the provisional tokenization of
Section~\ref{sec:mode20-stream-code}, which gives a common alphabet
for comparing block histograms. The pool search uses these
histograms to choose the number of pools and the block assignments,
accounting for the cost of signaling the pool IDs. The encoder
then holds the assignments fixed while selecting \(t\) and \(g\)
in Section~\ref{sec:mode20-selection}. Each block's final tokens
are coded with its assigned pool's model.

\subsection{Block formation and adaptive KT coding}

Divide run stream \(b\) into consecutive blocks of \(B\) runs
using Table~\ref{tab:mode20-block-sizes}. The last block may be
shorter. Let \(G=\lceil R_b/B\rceil\) be the block count.
The encoder assigns block \(r=1,\ldots,G\) to pool
\(k_r\in\{0,\ldots,K-1\}\). Blocks in a pool share a token model
and can occur at different positions in the stream. The pool of
run \(j\) is \(k(j)=k_{\lceil j/B\rceil}\).

\begin{table}[htbp]
\centering
\caption{Block length \(B\), in runs, by stream type and run count.}
\label{tab:mode20-block-sizes}
\begin{tabular}{@{}lrr@{}}
\hline
Run count \(R_b\) & Zero-runs & One-runs \\
\hline
\(R_b<3{,}000\)                         & 40  & 40  \\
\(3{,}000\le R_b<30{,}000\)             & 40  & 80  \\
\(30{,}000\le R_b<150{,}000\)           & 80  & 120 \\
\(150{,}000\le R_b\le1{,}000{,}000\)    & 120 & 160 \\
\(R_b>1{,}000{,}000\)                   & 160 & 200 \\
\hline
\end{tabular}
\end{table}

The basic model in each pool is adaptive Krichevsky--Trofimov
(KT)~\cite{krichevsky1981}. Let \(n_{k,a}\) be the number of preceding occurrences of
token \(a\) in pool \(k\), and put \(n_k=\sum_{a=0}^{A-1}n_{k,a}\).
The coder uses
\begin{equation}
  P_{\mathrm{KT},k}(a)=\frac{n_{k,a}+\tfrac12}{n_k+\tfrac A2}.
  \label{eq:mode20-kt}
\end{equation}
The counts start at zero. After coding a token, the encoder and
decoder increment its count in the corresponding pool. With
\(K=1\), these counts cover the entire stream.

\subsection{Selecting the number of pools and the block assignments}
\label{sec:mode20-pool-fit}

\paragraph{Pool-count bounds.}
Both streams at stage \(i\) use the bounds
\begin{align}
  K_{\max}
    &=\min\!\left\{32,\max\!\left\{1,
      \left\lfloor\frac{\sqrt{R_0+R_1}}{10}\right\rfloor
      \right\}\right\}, \label{eq:mode20-pool-limit}\\
  K_{\mathrm{size}}
    &=\min\!\left\{32,\max\!\left\{1,
      \left\lfloor\frac{\sqrt{|S_i|}}{10}\right\rfloor
      \right\}\right\}. \notag
\end{align}
Here \(|S_i|\) is the byte length of the residual at the
beginning of the stage. The search uses \(K_{\max}\) as its
upper limit, and the selector cost estimate uses
\(K_{\mathrm{size}}\) to price the pool count. Each stream
chooses its \(K\) and block assignments independently. If a
stream has a single block or \(K_{\max}=1\), it uses one pool
and proceeds to the joint search in Section~\ref{sec:mode20-selection}.

\paragraph{Scoring a candidate partition.}
Apply the provisional tokenization with \(t=t'\) and \(g=1\).
For each block \(r\), let \(h_{r,a}\) count the runs that this
tokenization maps to token \(a\). The histogram of block \(r\)
is \(\boldsymbol h_r=(h_{r,0},\ldots,h_{r,A'-1})\). For a proposed grouping of the \(G\) blocks into \(K\) pools,
let \(k_r\in\{0,\ldots,K-1\}\) be the pool ID of block \(r\).
The histogram of pool \(k\) is the sum of the histograms of
the blocks assigned to it, with entries
\[
  f_{k,a}=\sum_{r:k_r=k}h_{r,a}.
\]
All block and pool histograms use the same token alphabet
\(0,\ldots,A'-1\), determined by applying the provisional
tokenization to the entire run stream.

Let \(\widehat S(K,G)\) estimate the cost of signaling the pool
IDs of the \(G\) blocks. For \(K=1\), every ID is implicit and
\(\widehat S(1,G)=0\). For \(K>1\), the estimate treats each
batch of five IDs as a base-\(K\) integer, giving
\[
  \widehat S(K,G)=
  \left\lfloor\frac{G}{5}\right\rfloor
  \left\lceil5\log_2 K\right\rceil
  +\left\lceil(G\bmod 5)\log_2 K\right\rceil
\]
bits, including the possibly shorter final batch. The full partition score is
\begin{equation}
\begin{aligned}
  \widehat L_{\mathrm p}(t',\boldsymbol f_0,\ldots,\boldsymbol f_{K-1})
    ={}&F_{\mathrm p}(t')+4+\ell_\delta(A'-t'+1)\\
       &+\sum_{k=0}^{K-1}C(\boldsymbol f_k)+\widehat S(K,G).
\end{aligned}
  \label{eq:mode20-fit-score}
\end{equation}
The offset and threshold terms are fixed during this search.
For \(K=1\), \eqref{eq:mode20-fit-score} reduces to the
whole-stream cost in \eqref{eq:mode20-provisional-stream-cost}.

\paragraph{Selecting the pool count.}
The search begins with all blocks in one pool. It proposes one
split for each existing pool with at least two blocks, using the
procedure below. A valid split has two nonempty children. The
encoder ranks these proposals by the estimated reduction
\[
  C(\boldsymbol f)-C(\boldsymbol f^{(0)})-C(\boldsymbol f^{(1)}),
\]
where \(\boldsymbol f\) is the parent histogram and
\(\boldsymbol f^{(0)},\boldsymbol f^{(1)}\) are the child
histograms. It applies the highest-ranked valid split and
evaluates the resulting partition with
\eqref{eq:mode20-fit-score}, including the selector cost.
It computes new proposals for the children and reuses the
proposals for the other pools. It continues until \(K_{\max}\)
is reached or no valid split
remains and keeps the lowest-scoring partition visited,
including the initial one-pool partition. The retained
partition determines \(K\) and the assignments.

\paragraph{Constructing and refining a split.}
The encoder sorts the parent pool's blocks by mean provisional
token index and divides the sorted list into two nearly equal
parts. In a reassignment pass, it fixes the current histograms
and sends each block to the eligible pool minimizing
\begin{equation}
  D(r,k)=-\sum_{a=0}^{A'-1}h_{r,a}
    \log_2\frac{f_{k,a}+\tfrac12}
                 {\sum_{v=0}^{A'-1} f_{k,v}+\tfrac{A'}2}.
  \label{eq:mode20-pool-assignment}
\end{equation}
It recomputes the histograms from the new assignments before
the next pass. Starting from the initial split, the encoder computes a histogram
for each child pool. During a reassignment pass, it keeps both
histograms fixed and assigns each block to the child that minimizes
\(D(r,k)\) in \eqref{eq:mode20-pool-assignment}. After the sweep,
it recomputes the histograms from the new assignments. The encoder
stops when a sweep moves zero blocks or after four passes. After choosing a partition with
\(K>1\), the encoder tries one reassignment pass with all \(K\)
pools eligible and accepts it if \eqref{eq:mode20-fit-score}
decreases.

\subsection{Coding the pool IDs}
\label{sec:mode20-pool-selectors}

With one pool, every block has the implicit ID \(0\). For
\(K>1\), the encoder stores each pool's block count plus one in
Fib2 code and arithmetic-codes the IDs in block order. Let
\(r_d\) be the remaining number of IDs equal to \(d\), for
\(d=0,\ldots,K-1\). The next ID \(k\) is coded with probability
\[
  P_{\mathrm{ID}}(k)=\frac{r_k}{\sum_{d=0}^{K-1}r_d}.
\]
The encoder and decoder decrement \(r_k\) after processing
that ID. The encoder prefixes the selector payload with its
bit length, including arithmetic termination, in Elias delta
code.

\subsection{Prediction from the preceding run length}
\label{sec:mode20-token-prediction}

The token model also uses the preceding run length \(L_{j-1}\)
in stream order, even across pool boundaries. Write
\([\underline L_a,\overline L_a]\) for the length interval of
token \(a\). It is \([a+1,a+1]\) for a direct token and
\eqref{eq:mode20-group} for a group token. Define
\[
  z_a^-=\log_2(\underline L_a-\tfrac12),\qquad
  z_a^+=\log_2(\overline L_a+\tfrac12),\qquad
  \mu_j=\tfrac18\operatorname{round}(8\log_2 L_{j-1}).
\]
Using the standard normal cumulative distribution \(\Phi\),
the recent-length predictor assigns normalized mass on the
log-length scale and mixes in a uniform component,
\begin{equation}
  P_{\mathrm{near},j}(a)=0.99\,
  \frac{\Phi(z_a^+-\mu_j)-\Phi(z_a^--\mu_j)}
       {\Phi(z_{A-1}^+-\mu_j)-\Phi(z_0^--\mu_j)}
  +\frac{0.01}{A}.
  \label{eq:mode20-recent}
\end{equation}

Each pool learns a mixture from nine candidate weights.
For zero-runs use \(\lambda_0^\circ=0.15\), and for one-runs
use \(\lambda_1^\circ=0.05\). Candidate \(m\) has weight
\(\lambda_{b,m}=\lambda_b^\circ\rho_m\), with multipliers and
initial posterior probabilities
\[
  \begin{aligned}
    \boldsymbol\rho &= (0,\,0.25,\,0.5,\,0.75,\,1,\,1.5,\,2,\,3,\,4),\\
    \boldsymbol w_k &= \tfrac1{105}(6,\,4,\,8,\,8,\,64,\,8,\,4,\,2,\,1).
  \end{aligned}
\]
For \(j>1\) and \(k=k(j)\), candidate \(m\) gives
\[
  P_{k,m,j}(a)=(1-\lambda_{b,m})P_{\mathrm{KT},k}(a)
                    +\lambda_{b,m}P_{\mathrm{near},j}(a).
\]
The base distribution is
\begin{equation}
  P_j(a)=\sum_m w_{k,m}P_{k,m,j}(a)
        =(1-\bar\lambda_k)P_{\mathrm{KT},k}(a)
            +\bar\lambda_kP_{\mathrm{near},j}(a),
  \label{eq:mode20-mixture}
\end{equation}
where \(\bar\lambda_k=\sum_m w_{k,m}\lambda_{b,m}\) starts
at \(\lambda_b^\circ\). After processing token \(a_j\), the
encoder and decoder update the posterior probabilities using
the pre-update distributions,
\begin{equation}
  w_{k,m}\gets w_{k,m}\frac{P_{k,m,j}(a_j)}{P_j(a_j)}.
  \label{eq:mode20-bayes-update}
\end{equation}
They then increment the KT count of \(a_j\). The first run
uses KT alone and updates only the KT counts. Each reconstructed
length provides the preceding length for the next prediction.

\subsection{Binary correction for one-run lengths}
\label{sec:mode20-one-run-predictor}

For run \(j\) in the one-run stream, let \(Y_j=1\) if \(L_j>1\)
and \(Y_j=0\) if \(L_j=1\). The correction models this binary
event using one of two contexts.

\begin{itemize}
\item The \emph{gap context} counts the length-one runs since the
most recent run of length at least two. The history \(4,1,1\),
for example, gives gap \(2\). The bins are \(0,1,2,3\),
\(4\)--\(7\), \(8\)--\(15\), \(16\) or more, and a separate bin
for the absence of an earlier longer run.
\item The \emph{recent-count context} counts runs of length at
least two in the preceding eight runs, using the available history
at the start of the stream. The bins are zero, one, two, and
three or more.
\end{itemize}

History follows stream order across block boundaries. In context
\(h\) of pool \(k\), let \(M_{k,h}\) count preceding runs and
\(U_{k,h}\) count those of length at least two. Put
\(q_{0,j}=1-P_j(0)\). The correction changes the probability of
a longer run to \(q_j\) and rescales the token probabilities,
\begin{align}
  q_j&=\frac{U_{k,h}+16q_{0,j}}{M_{k,h}+16},
       \label{eq:mode20-binary-correction}\\
  P_j^*(0)&=1-q_j,\qquad
  P_j^*(a)=\frac{q_j}{q_{0,j}}P_j(a)\quad(a>0).
       \label{eq:mode20-binary-adjusted-token}
\end{align}
The correction rescales the longer-run probabilities by a
common factor.
After run \(j\), the encoder and decoder add one to \(M_{k,h}\)
and \(Y_j\) to \(U_{k,h}\). The weight update
\eqref{eq:mode20-bayes-update} uses the base distribution \(P_j\).

\paragraph{Predictor selection and signaling.}
With the final tokenization and offset codes fixed, the encoder
tests the gap context, the recent-count context, and the base
distribution on the whole one-run stream. It retains the shortest
trial including its predictor identifier. When individual choices
are enabled and \(K>1\), the trials also give a binary log loss
for each pool,
\[
  -\sum_{j:k(j)=k}
    \bigl[Y_j\log_2 q_j+(1-Y_j)\log_2(1-q_j)\bigr],
\]
using \(q_j=q_{0,j}\) for the base distribution. The encoder
proposes the lowest-loss predictor for each pool after adding the
identifier cost. If the proposed choices differ, it encodes the
combined assignment and compares its size, including identifiers,
with the best shared choice. The selected trial supplies the
coded stream.

With pool-specific choices enabled, the prefix codes \texttt{0},
\texttt{10}, and \texttt{11} identify the gap context, recent-count
context, and base distribution. For \(K>1\), a flag indicates
whether there is one identifier for the stream or one per pool in
pool order. In shared-only mode, a two-bit field encodes the base,
gap, and recent-count choices as \(0,1,2\), respectively.

\section{Offset coding}
\label{sec:mode20-offset-coding}

An entropy-coded length class followed by a residual within its
range is also used for length coding in DEFLATE and
Zstandard~\cite{deutsch1996,collet2021}. In our archiver, the residual
is a run-length offset and its coding method is chosen per group.

\subsection{Truncated binary coding}

For group \(e\), put \(q_e=\lfloor\log_2 m_e\rfloor\) and
\(s_e=2^{q_e+1}-m_e\). For \(u<s_e\), encode \(u\) in \(q_e\)
bits. For \(u\ge s_e\), encode \(u+s_e\) in \(q_e+1\) bits.
The codeword length is
\begin{equation}
  \ell_e(u)=
  \begin{cases}
    q_e,   & 0\le u<s_e,\\
    q_e+1, & s_e\le u<m_e .
  \end{cases}
  \label{eq:mode20-offset-width}
\end{equation}
The decoder reads \(q_e\) bits as an integer \(v\). If \(v<s_e\),
the offset is \(v\). Otherwise, the decoder reads a further bit
\(x\) and recovers \(u=2v+x-s_e\). The run-stream arithmetic
coder processes these bits as equiprobable binary decisions.

\subsection{Forward coding and the offset frequency table}
\label{sec:mode20-offsets}

For a selected group \(e\), let \(f_u\) count occurrences of
offset \(u\) in that group over the entire run stream, for
\(u=0,\ldots,m_e-1\). The forward model for the group is shared
across the stream's pools. The encoder and decoder start with
\(r_u=f_u\), code an offset with probability
\[
  P(u)=\frac{r_u}{\sum_{v=0}^{m_e-1}r_v},
\]
and decrement \(r_u\) after using offset \(u\).

The group's frequency table begins with \(N_e=\sum_{u=0}^{m_e-1}f_u\)
and \(f_0+1\) in Elias delta code. Encoding \(f_0+1\) allows
\(f_0=0\) while keeping the code argument positive. The next
\(m_e-2\) counts are represented by the differences
\(\Delta_u=f_u-f_{u-1}\) for \(1\le u\le m_e-2\). The encoder
maps each difference to \(2\Delta_u\) if it is nonnegative and
to \(-2\Delta_u-1\) otherwise. It writes the minimum width \(w_e\)
for these mapped values in a six-bit field, followed by the
values at that width. If all differences vanish or the list is
empty, \(w_e=0\). The decoder recovers the last count as
\(f_{m_e-1}=N_e-\sum_{u=0}^{m_e-2} f_u\). The table therefore costs
\begin{equation}
  H_e=\ell_\delta(N_e)+\ell_\delta(f_0+1)+6+(m_e-2)w_e
  \label{eq:mode20-offset-header}
\end{equation}
bits.

\subsection{Selecting and signaling the offset codes}
\label{sec:mode20-offset-selection}

For an observed group \(e\), use its offset histogram
\(\boldsymbol f=(f_0,\ldots,f_{m_e-1})\) and truncated-binary
cost \(F_e=\sum_{u=0}^{m_e-1}f_u\ell_e(u)\). The encoder tests
forward coding when \(E(\boldsymbol f)+H_e+10<F_e\), using
\eqref{eq:mode20-enumerative-length} over the \(m_e\) offsets.
It measures the standalone arithmetic payload \(B_e\) and
provisionally selects the forward model if \(B_e+H_e+8<F_e\).
Let \(e_{\max}\) be the largest group index present in the
stream. The encoder uses these selections if their combined
saving \(\sum_e(F_e-B_e-H_e)\), over the provisionally selected
groups, exceeds \(e_{\max}+1+8\).

If forward coding is enabled and the stream contains grouped
lengths, the offset information starts with a flag. A \(0\)
selects truncated binary for every group. A \(1\) is followed
by a selection bit for each group \(0,\ldots,e_{\max}\), in
order. A group bit of \(1\) selects forward coding and is
followed immediately by that group's frequency table. A \(0\)
selects truncated binary and also covers an unobserved group.

\section{Joint parameter selection and stream framing}
\label{sec:mode20-selection}

\subsection{Selecting the threshold and first group size}

Once the block assignments are fixed, the encoder selects the
final pair \((t,g)\) for each nonempty run stream. It builds a
run-length histogram for each pool. For a candidate pair, each
distinct length contributes its multiplicity to the corresponding
token count \(f_{k,a}\). Write \(A_{t,g}\) for the candidate token
alphabet size and \(N_k=\sum_{a=0}^{A_{t,g}-1} f_{k,a}\) for the
run count of pool \(k\). Multiplying the successive KT
probabilities in \eqref{eq:mode20-kt} gives the ideal token cost
\begin{equation}
  B_{\mathrm{KT}}(t,g)=\sum_{k=0}^{K-1}\log_2\!\left[
     \frac{\Gamma(N_k+A_{t,g}/2)}{\Gamma(A_{t,g}/2)}
     \prod_{a=0}^{A_{t,g}-1}
       \frac{\Gamma(1/2)}{\Gamma(f_{k,a}+1/2)}
  \right].
  \label{eq:mode20-kt-fit-cost}
\end{equation}
Using \eqref{eq:mode20-offset-width}, the truncated-binary
offset cost is
\begin{equation}
  F(t,g)=\sum_{j:L_j>t}\ell_{e_j}(u_j),
  \label{eq:mode20-truncated-offset-cost}
\end{equation}
where \(e_j\) and \(u_j\) are the group and offset of \(L_j\).
The same histograms suffice for this sum by weighting each
offset code length with the multiplicity of its run length.

Put \(P(t,g)=B_{\mathrm{KT}}(t,g)+F(t,g)+2\), allowing two
bits for arithmetic termination. The score is
\begin{equation}
  \widehat L_{\mathrm{basic}}(t,g)=
  8+\ell_\delta(A_{t,g}-t+1)+P(t,g)
   +\ell_\delta(\lfloor P(t,g)\rfloor).
  \label{eq:mode20-basic-threshold}
\end{equation}
The encoder minimizes it over \(t=3,\ldots,18\) and
\(g=2,\ldots,16\), breaking ties by smaller \(t\) and then
smaller \(g\). The eight bits encode \(t-3\) and \(g-1\).
The two Elias delta terms account for the alphabet extension
and the estimated payload length. The run count and pool fields
are fixed across this search. The encoder then evaluates the
optional offset and one-run refinements on the selected
representation.

\subsection{Archive and stream layout}
\label{sec:mode20-framing}

The archive header identifies the format and enabled refinements
and stores the input size, checksum, BWT primary index, and
byte--frequency pairs. Each stage record begins with \(M[1]\)
and a check bit that indicates whether the mask ends in a
zero-run. The decoder derives the run order from the first bit
and the run counts, and checks the final run type against the
check bit. The zero-run and one-run stream records follow in
that order.

A stream record starts with \(R_b+1\) in Elias delta code.
For a nonempty stream, the fields in
Table~\ref{tab:mode20-stream-layout} follow in order.

\begin{table}[htbp]
\centering
\caption{Fields after the run count of a nonempty stream.}
\label{tab:mode20-stream-layout}
\begin{tabular}{@{}ll@{}}
\hline
Field & Representation \\
\hline
Threshold \(t-3\) & Four bits \\
Pool count \(K-1\) & Five bits \\
Alphabet extension \(A-t+1\) & Elias delta code \\
First group size \(g-1\) & Four bits \\
Pool information & For \(K>1\), Section~\ref{sec:mode20-pool-selectors} \\
Predictor choice & For enabled one-run prediction, Section~\ref{sec:mode20-one-run-predictor} \\
Offset information & When applicable, Section~\ref{sec:mode20-offset-selection} \\
Run-length payload & Elias delta bit length, then payload \\
\hline
\end{tabular}
\end{table}

A single arithmetic-coder state processes the tokens and offsets
in run order across all blocks of a stream. The encoder finishes
this state once and writes the actual payload bit length, including
termination, before the payload. The decoder reads the block
assignments and model choices from the preceding fields.

\section{Benchmarking}
\label{sec:mode20-benchmarking}

We benchmarked our archiver with its default settings against
\texttt{zstd} (level~22, ultra, single-threaded), \texttt{bzip2}
(level~9), and 7-Zip PPMd
(\texttt{-m0=PPMd} \texttt{-mx=9} \texttt{-mmt=1} \texttt{-mf=off}).
The five input files ranged from \(439\,747\) to \(100\,000\,000\)
bytes. Each method encoded and decoded each file once. All 30
reported round trips passed verification. The \texttt{bzip2} entries,
marked by \(\dagger\), come from an earlier benchmark run on the same files.

Ablation~2 uses the groups of Section~\ref{sec:mode20-stream-code},
the offset coding of Section~\ref{sec:mode20-offset-coding},
and one adaptive KT model per run stream. Ablation~3 adds the
block assignments and pools of Section~\ref{sec:mode20-regional-models}
and uses one KT model per pool. Both ablations fix \(t=18\)
across all files and use KT probabilities for the length tokens
throughout. The encoder times include pool fitting in Ablation~3.
\footnote{The source code is available on
\href{https://github.com/zavadsky/SymbolEliminator}{https://github.com/zavadsky/SymbolEliminator}.}

Table~\ref{tab:mode20-benchmark-ratios} gives each input size in bytes
and the compression ratio, computed as the input size divided by the
complete archive size.
Table~\ref{tab:mode20-benchmark-times} reports wall-clock times in
seconds, including process startup and file I/O.

\begin{table}[htbp]
\centering
\caption{Compression ratios. The largest ratio for each file is in bold.}
\label{tab:mode20-benchmark-ratios}
\small
\setlength{\tabcolsep}{3pt}
\begin{tabular}{@{}l*{7}{r}@{}}
\hline
File & Input (bytes) & Our archiver & Abl.~2 & Abl.~3 & \texttt{zstd}
     & \texttt{bzip2}\({}^{\dagger}\) & 7-Zip PPMd \\
\hline
\texttt{hp1.txt} & \(439\,747\) & 3.810 & 3.691 & 3.755 & 3.192 & 3.677 & \textbf{3.876} \\
\texttt{bible.txt} & \(4\,047\,392\) & 5.419 & 5.184 & 5.367 & 4.536 & 4.786 & \textbf{5.524} \\
\texttt{dickens} & \(10\,192\,446\) & 4.456 & 4.209 & 4.421 & 3.577 & 3.641 & \textbf{4.470} \\
\texttt{webster} & \(41\,458\,703\) & \textbf{6.320} & 5.949 & 6.275 & 4.917 & 4.796 & 5.971 \\
\texttt{enwik8} & \(100\,000\,000\) & \textbf{4.696} & 4.401 & 4.664 & 3.957 & 3.447 & 4.316 \\
\hline
\end{tabular}
\end{table}

\begin{table}[htbp]
\centering
\caption{Encoding and decoding times in seconds, rounded to the nearest
millisecond. The shortest recorded time for each file and operation is in bold.}
\label{tab:mode20-benchmark-times}
\small
\setlength{\tabcolsep}{3.5pt}
\begin{tabular}{@{}l*{6}{r}@{}}
\hline
File & Our archiver & Abl.~2 & Abl.~3 & \texttt{zstd}
     & \texttt{bzip2}\({}^{\dagger}\) & 7-Zip PPMd \\
\hline
\multicolumn{7}{@{}l}{\emph{Encoding}} \\
\texttt{hp1.txt} & 0.330 & 0.102 & 0.163 & 0.202 & \textbf{0.063} & 0.095 \\
\texttt{bible.txt} & 1.606 & 0.577 & 0.800 & 2.276 & \textbf{0.376} & 0.926 \\
\texttt{dickens} & 4.988 & 1.782 & 2.915 & 9.252 & \textbf{0.907} & 3.703 \\
\texttt{webster} & 16.375 & 8.043 & 7.771 & 40.828 & \textbf{3.993} & 10.280 \\
\texttt{enwik8} & 46.393 & 19.437 & 23.175 & 128.304 & \textbf{9.303} & 29.203 \\
\hline
\multicolumn{7}{@{}l}{\emph{Decoding}} \\
\texttt{hp1.txt} & 0.092 & 0.064 & 0.068 & \textbf{0.027} & 0.043 & 0.115 \\
\texttt{bible.txt} & 0.462 & 0.360 & 0.405 & \textbf{0.035} & 0.206 & 0.970 \\
\texttt{dickens} & 1.468 & 1.337 & 1.144 & \textbf{0.081} & 0.534 & 3.720 \\
\texttt{webster} & 5.795 & 3.577 & 4.848 & \textbf{1.274} & 1.906 & 12.778 \\
\texttt{enwik8} & 18.546 & 11.980 & 13.305 & \textbf{0.372} & 5.951 & 36.251 \\
\hline
\end{tabular}
\end{table}

Our archiver produces smaller archives than \texttt{zstd} and \texttt{bzip2}
on all five files. It also gives the smallest archives on
\texttt{enwik8} and \texttt{webster}, reducing the archive size by
8.10\% and 5.52\%, respectively, relative to PPMd. PPMd gives the
smallest archive on the other three files.

Adding blocks and pools in Ablation~3 reduces archive size by
1.71\% to 5.63\% relative to Ablation~2. Both ablations
encode and decode faster than the full archiver on all five files.
\texttt{zstd} has the shortest recorded decoding times. Our archiver
encodes faster than \texttt{zstd} on four files and decodes faster
than PPMd on all five.

\end{document}